\documentclass[%
 reprint,
superscriptaddress,
 amsmath,amssymb,
 aps,
prb,
]{revtex4-2}

\usepackage{graphicx}% Include figure files
\usepackage{dcolumn}% Align table columns on decimal point
\usepackage{bm}% bold math
\usepackage{caption}
\usepackage{here}
\usepackage{subcaption}
\usepackage{hyperref}% add hypertext capabilities
\usepackage{textgreek}
\usepackage{braket}
\usepackage{mathrsfs}
\usepackage{physics}
\usepackage[utf8]{inputenc}
\usepackage{comment}
\usepackage{color}
\renewcommand{\Im}{\operatorname{Im}}

\begin{document}

\title{Electron correlation effects on the intrinsic anomalous Hall and Nernst effect}
\author{Takuya Matsumoto}
 \email{matsumoto.takuya.q3@dc.tohoku.ac.jp}
 \affiliation{Department of Physics, Tohoku University, Sendai 980-8578, Japan}
\author{Takashi Koretsune}
 \email{koretsune@cmpt.phys.tohoku.ac.jp}
 \affiliation{Department of Physics, Tohoku University, Sendai 980-8578, Japan}
 \affiliation{International Quantum Materials Center (Q$^2$), Advanced Institute for Materials Research (WPI-AIMR), Tohoku University, Sendai 980-8577, Japan}

\date{\today}

\begin{abstract}
Recent progress on frustrated lattice systems and twisted multilayer systems has highlighted the importance of the interplay between electron correlations and electronic band topology in transport phenomena. However, theoretical analyses of anomalous Hall conductivity (AHC) and anomalous Nernst conductivity (ANC) are commonly based on the Bloch-wavefunction representation, which cannot systematically incorporate correlation effects. Here, we develop a Green's-function-based approach combined with dynamical mean-field theory (DMFT) for calculating the intrinsic AHC and ANC in correlated systems. By employing a recently proposed finite-temperature formulation of orbital magnetization, we efficiently include the magnetization-current correction required for the ANC. We apply the method to the Haldane--Hubbard model and demonstrate its validity in the noninteracting limit as well as its applicability to correlated regimes. We find that the conventional Mott relation based on the chemical-potential derivative of the AHC can break down in interacting systems, whereas the generalized relation between the ANC and the corresponding spectral Hall conductivity remains valid. These results provide useful guidance for discussing the Mott relation for transverse transport in strongly correlated electron systems.
\end{abstract}

\maketitle

\section{\label{sec:intro}INTRODUCTION}
The topological and geometrical properties of electronic structures have provided a powerful framework for understanding and classifying a wide range of material responses, while also enabling the prediction of unexplored phenomena and guiding the design of materials with desired functionalities~\cite{Review_topological_ins,Review_Weyl_semimetal,Review_magnetic_topological_materials}. Remarkable examples are the anomalous Hall effect (AHE) and anomalous Nernst effect (ANE)~\cite{Berry_AHEANE}. The AHE and ANE refer to transverse electric and thermoelectric responses that appear even in the absence of an external magnetic field. These responses can arise in magnetic materials when magnetic order breaks time-reversal symmetry. Although extrinsic mechanisms, such as skew scattering~\cite{skew_scattering} and side-jump mechanism~\cite{side_jump}, can also contribute to these effects, the intrinsic contribution originating from the geometrical properties of the electronic structure~\cite{Karplus_Luttinger} often plays a central role. These intrinsic transverse responses offer promising opportunities for applications in spintronics and thermoelectric conversion~\cite{Review_topological_magnets, Energy_harvesting}. To realize such applications, it is essential to identify materials with large response coefficients.

Recent studies of frustrated lattice systems and twisted multilayer systems have highlighted the importance of the interplay between electron correlation and electronic band topology for transport properties \cite{Kondo_review}. In these systems, the real-space geometry can induce destructive quantum interference, giving rise to flat bands with nontrivial topology, where both electron correlation and electronic band topology are crucial. 

In this context, previous experimental studies on intrinsic AHE and ANE \cite{Co2MnGa,Fe3X,GdCo5} have shown temperature dependences that are qualitatively consistent with first-principles calculations, while quantitative discrepancies remain. In previous analyzes, these discrepancies have often been discussed in terms of a uniform renormalization of the band structure along the energy axis caused by electron correlation effects. This interpretation suggests that electron correlations play an important role in anomalous transport phenomena. However, for a quantitative comparison with experiment, it is essential to evaluate the anomalous Hall and anomalous Nernst conductivities directly while incorporating correlation effects beyond the single particle description.

Furthermore, from the viewpoint of searching for materials with large transverse thermoelectric response, correlation-induced band renormalization can compress the relevant energy scales. This renormalization brings more Berry curvature contributions into the thermal energy window around the Fermi level and can potentially enhance the anomalous Nernst conductivity (ANC) at a given temperature. This is because the intrinsic ANC can be expressed as the summation of Berry curvature around the Fermi level (see Appendix \ref{appendix:Bloch}). Therefore, it is highly meaningful to extend the scope of material exploration to strongly correlated systems as well.

First-principles calculations based on the single-particle Bloch-band picture have successfully described intrinsic anomalous Hall conductivity (AHC) and anomalous Nernst conductivity (ANC), transverse component of thermoelectric tensor, in weakly correlated materials~\cite{AHC_bcc_Fe,AHC_wan_int,ANC_derive}.
The AHC, $\sigma_{\mu\nu}$, and ANC, $\alpha_{\mu\nu}$, are defined through
\begin{align}
j^\mu
=
\sigma_{\mu\nu}E^\nu
+
\alpha_{\mu\nu}(-\partial_\nu T),
\label{eq:def_AHC_ANC}
\end{align}
where $j^\mu$, $E^\nu$, and $\partial_\nu T$ denote the electric current density, electric field, and temperature gradient, respectively. Within the conventional Bloch-band approach, the intrinsic AHC and ANC are evaluated from the Berry curvature of electronic states, typically using DFT calculations combined with Wannier interpolation. The explicit expressions are summarized in Appendix~\ref{appendix:Bloch}.

This single-particle framework has enabled efficient first-principles and high-throughput calculations of AHC and ANC in weakly correlated materials \cite{high-throughput_6,high-throughput_5,high-throughput_3,high-throughput_2,high-throughput_1,Fe3X,high-throughput_7,high-throughput_8}. However, its direct applicability is limited in strongly correlated systems, where many-body effects can substantially modify the electronic structure and transport responses. Green's-function-based approaches combined with dynamical mean-field theory (DMFT)~\cite{Review_DMFT} have been employed to investigate the effects of electron correlations on the AHC in interacting settings~\cite{Orbmag_and_AHE}. Nevertheless, a corresponding treatment of the ANC in correlated systems is considerably less developed. In particular, unlike the AHC, the evaluation of the ANC using Green's function requires special care because the Kubo formula alone does not directly yield the transport coefficient.

In order to estimate the macroscopic transport coefficient of transverse thermoelectric transport in time-reversal-symmetry-broken systems, a magnetization-current contribution must also be taken into account \cite{ANC_derive,Energy_magnetization,Review_thermal_transport}. This correction is particularly important for ANC, for which the magnetization-current contribution is associated with the orbital magnetization \cite{Energy_magnetization,ANC_derive}. While similar contributions have been discussed in both single-particle and many-body frameworks for the thermal Hall effect \cite{Energy_magnetization,magnon_thermal_Hall,Koyama}, their treatment for the ANC has been developed mainly within the single-particle picture \cite{ANC_derive}, and a general many-body formulation remains much less explored.

Several Green's-function formulations of orbital magnetization in correlated or disordered systems have been proposed \cite{Orbital_magnetization_1,Orbital_magnetization_2,Orbital_magnetization_3,Orbital_magnetization_4}. However, their applications have mainly focused on the zero-temperature limit. At finite temperature, these formulations generally require integrations over inverse temperature or chemical potential, which can become computationally expensive when combined with DMFT because independent self-consistent calculations are required at different temperatures or chemical potentials. Recently, a formulation of finite-temperature orbital magnetization has been proposed that avoids these additional integrations \cite{Orbital_magnetization_new}. In this work, we employ this formulation to construct an efficient Green's-function-based scheme for evaluating the AHC and ANC in correlated systems. As a simple example, we apply this method to the Haldane-Hubbard model within DMFT.

This paper is organized as follows. We introduce our proposed calculation method in the next section. The following section Sec.~\ref{sec:Haldane-Hubbard} indicates the model we used for the benchmark and the details of parameters in DMFT calculation. In Sec.~\ref{sec:Result}, we show how Green's-function-based method reproduces the results obtained by conventional Bloch-wavefunction-based method at the noninteracting limit and its application to interacting systems. Finally, we discuss the correlation effects on topological transport properties based on the results we obtained. In particular, we discuss the similarities and differences between the noninteracting and interacting cases regarding the Mott relation between the intrinsic AHC and ANC.

\section{\label{sec:Formulation}Formulation for AHC and ANC}
We explain how to compute the intrinsic anomalous Hall conductivity (AHC) and the intrinsic anomalous Nernst conductivity (ANC) of correlated materials. The calculation flow is as follows. First, we define the tight-binding model including the Hubbard interaction term. Next, we obtain the full Green's function within DMFT. We then evaluate the $\bm{j}$-$\bm{j}$ and $\bm{j}$-$\bm{j_Q}$ correlation functions and extract the corresponding transport coefficients by analytic continuation. The important point is that we must account for the magnetization current contribution to the transverse thermoelectric coefficient, because systems with finite AHC and ANC are always time-reversal symmetry broken.

For later use, we introduce the linear-response coefficients $L_{ij}^{\mu\nu}$ through
\begin{align}
j^\mu
&=
L_{11}^{\mu\nu}E^\nu
+
L_{12}^{\mu\nu}
\left(-\frac{\partial_\nu T}{T}\right),\\
j_Q^\mu
&=
L_{21}^{\mu\nu}E^\nu
+
L_{22}^{\mu\nu}
\left(-\frac{\partial_\nu T}{T}\right),
\end{align}
where $j^\mu$ and $j_Q^\mu$ are the electric and heat current densities, respectively. Comparing these expressions with Eq.~\eqref{eq:def_AHC_ANC}, the AHC and ANC are given by
\begin{align}
\sigma_{\mu\nu}&=L_{11}^{\mu\nu},\\
\alpha_{\mu\nu}&=\frac{L_{12}^{\mu\nu}}{T}.
\end{align}

In this section, we first show the derivation of AHC and ANC in Green's-function-based method. Then, we briefly summarize the new formulation of finite-temperature orbital magnetization proposed in Ref. \cite{Orbital_magnetization_new}.

\subsection{\label{sec:AHC}Anomalous Hall conductivity calculation}
After obtaining full Green's functions, we compute intrinsic contribution of AHC, $\sigma_{\mu\nu}$, from the $\bm{j}$-$\bm{j}$ correlation function, $\Phi_{11,\mu\nu}(\hbar\omega+i\delta)$, using the Kubo formula as
\begin{align}
\sigma_{\mu\nu}&=L_{11}^{\mu\nu}=\mathscr{L}_{11}^{\mu\nu},\label{eq:sigma_Green}\\
\mathscr{L}_{11}^{\mu\nu}&\equiv\lim_{\omega\rightarrow0}\frac{\Phi_{11}^{\mu\nu}(\hbar\omega+i\delta)-\Phi_{11}^{\mu\nu}(0)}{i\omega},\\
\Phi_{11}^{\mu\nu}(\hbar\omega+i\delta)&=\Phi_{11}^{\mu\nu}(i\omega_m)|_{(i\omega_m\rightarrow\hbar\omega+i\delta)},
\end{align}
where $\hbar$ is the reduced Planck constant and $\delta$ is infinitesimal positive constant, respectively. $\mathscr{L}_{11}^{\mu\nu}$ refers to the linear response coefficient obtained by the Kubo formula (see Appendix~\ref{appendix:A} for a detailed definition). $\Phi_{11}^{\mu\nu}(\hbar\omega+i\delta)$ is obtained by analytic continuation from $\Phi_{11}^{\mu\nu}(i\omega_m)$. 

In the infinite-dimensional limit, vertex corrections to electric current-electric current correlation functions vanish for conventional single-band Hubbard models~\cite{vertex,Review_DMFT,vertex_heat_current}. Furthermore, for the Haldane-Hubbard model considered in this work, the $C_3$ rotational symmetry ensures that the vertex corrections to the electric current-electric current correlation functions vanish within single-site DMFT even in two dimensions (see Appendix~\ref{appendix:B} for a detailed discussion). Therefore, in the absence of vertex corrections, the $\bm{j}$-$\bm{j}$ correlation function, $\Phi_{11}^{\mu\nu}(i\omega_m)$, is given as 
\begin{align}
    \Phi_{11}^{\mu\nu}&(i\omega_m)\nonumber\\
    &=-\frac{e^2k_BT}{V}\sum_{\bm{k},n}\mathrm{Tr}[\hat{v}_{\bm{k}}^\mu G(\bm{k},i\epsilon_n) \hat{v}_{\bm{k}}^\nu G(\bm{k},i\epsilon_n-i\omega_m)],
\end{align}
where $k_B,T,V,i\omega_m$ and $i\epsilon_n$ are the Boltzmann constant, absolute temperature, the volume of the system, bosonic and fermionic Matsubara frequencies, respectively. For the velocity operator, $\hat{\bm{v}}_{\bm{k}}$, we use the following expression
\begin{align}
    \hat{\bm{v}}_{\bm{k}}=&\frac{1}{\hbar}\sum_{l,\bm{k}}\frac{\partial\varepsilon_l(\bm{k})}{\partial\bm{k}}\hat{c}_{l\bm{k}}^\dagger\hat{c}_{l\bm{k}}\nonumber\\
    &+\frac{1}{\hbar}\sum_{l\neq l',\bm{k}}(\varepsilon_l(\bm{k})-\varepsilon_{l'}(\bm{k}))\bra{u_{l'\bm{k}}}\frac{\partial}{\partial \bm{k}}\ket{u_{l\bm{k}}}\hat{c}_{l'\bm{k}}^\dagger\hat{c}_{l\bm{k}},\label{eq:velocity}
\end{align}
where $\varepsilon_{l}(\bm{k})$ and $\ket{u_{l\bm{k}}}$ are eigenvalues and eigenvectors for band index, $l$, and wave vector, $\bm{k}$, respectively. For intrinsic contribution of AHC, the inter-band terms of velocity operator is important, which is contrast to the case of longitudinal electrical resistivity \cite{Namerikawa}.

\subsection{\label{sec:ANC}Anomalous Nernst conductivity calculation}
In contrast to the AHC, the ANC contains a magnetization-current correction. The intrinsic contribution of ANC, $\alpha_{\mu\nu}$, can be calculated as
\begin{align}
    \alpha_{\mu\nu}&=\frac{L_{12}^{\mu\nu}}{T}=\frac{\mathscr{L}_{12}^{\mu\nu}+\epsilon_{\mu\nu\lambda}M^\lambda}{T}\label{eq:alpha_Green},
\end{align}
where $\mathscr{L}_{12}^{\mu\nu}$ is the term originating from the Kubo formula, and $M^\lambda$ is orbital magnetization term (see Appendix~\ref{appendix:A} for details). For the first term $\mathscr{L}_{12}^{\mu\nu}$, it can be calculated in a similar way as $\mathscr{L}_{11}^{\mu\nu}$,
\begin{align}
    \mathscr{L}_{12}^{\mu\nu}&\equiv\lim_{\omega\rightarrow0}\frac{\Phi_{12}^{\mu\nu}(\hbar\omega+i\delta)-\Phi_{12}^{\mu\nu}(0)}{i\omega},\\
    \Phi_{12}^{\mu\nu}(\hbar\omega+i\delta)&=\Phi_{12}^{\mu\nu}(i\omega_m)|_{(i\omega_m\rightarrow\hbar\omega+i\delta)}.
\end{align}
On the other hand, the formulation of the orbital magnetization term is complicated, so that we explain its derivation in Sec. \ref{sec:orb_mag}.

As in the case of the electric current-electric current response, in the infinite-dimensional limit, vertex corrections to
electric current-heat current correlation functions vanish for conventional single-band Hubbard models~\cite{vertex_heat_current}. Furthermore, for the Haldane-Hubbard model considered in this work, the $C_3$ rotational symmetry ensures that the vertex corrections to electric current-heat current correlation functions vanish within single-site DMFT even in two dimensions (see Appendix~\ref{appendix:B} for a detailed discussion). Therefore, in the absence of vertex corrections, the $\bm{j}-\bm{j_Q}$ correlation function, $\Phi_{12}^{\mu\nu}(i\omega_m)$, is given as 
\begin{align}
    \Phi_{12}^{\mu\nu}(i\omega_m)&=-\frac{ek_BT}{V}\sum_{\bm{k},n}(i\epsilon_n-\frac{i\omega_m}{2})\nonumber\\
    &\mathrm{Tr}[\hat{v}_{\bm{k}}^\mu G(\bm{k},i\epsilon_n) \hat{v}_{\bm{k}}^\nu G(\bm{k},i\epsilon_n-i\omega_m)].
\end{align}
Here, we use the velocity operator, $\hat{\bm{v}}_{\bm{k}}$, defined by Eq.~\eqref{eq:velocity}. 

\subsection{\label{sec:orb_mag}Finite-temperature orbital magnetization}
In this section, we briefly summarize the derivation of the new formula of finite-temperature orbital magnetization proposed in Ref.~\cite{Orbital_magnetization_new}. The difficulties existing on the conventional formalism are explained in Appendix~\ref{appendix:C}.

The thermodynamic definition of finite-temperature orbital magnetization is given as
\begin{align}
    \bm{M}=-(\frac{\partial \Omega}{\partial \bm{B}})_{\mu,T,\bm{B}=0},\label{eq:def_M_main}
\end{align}
where $\Omega$, $\bm{B}$, $\mu$ and $T$ are the grand potential, the magnetic field, the chemical potential and the temperature, respectively.
In order to derive the exact formula of finite-temperature orbital magnetization, magnetic field, $\bm{B}$, expansion of the grand potential, $\Omega$, is needed. The conventional derivations usually avoid the direct evaluation of the grand potential, $\Omega$ (see Appendix~\ref{appendix:C}).

Recent paper \cite{Orbital_magnetization_new} proposed the new approach for the magnetic field, $\bm{B}$, expansion of the thermodynamic potential, $\Omega$, starting with Luttinger-Ward functional as
\begin{align}
 \Omega = -T \mathrm{Tr}\ln G^{-1} -T \mathrm{Tr}(\Sigma G) + \Phi [G],
 \label{eq:Luttinger_Ward}
\end{align}
where $G$, $\Sigma$ and $\Phi$ are the full Green's function, self-energy and Luttinger-Ward functional, respectively.
In the weak-field regime, the magnetic field enters the Dyson equation through the Moyal product, $\star=e^{-i\frac{eB\epsilon_{ab}}{2}\overleftarrow{\partial}_{k_a}\overrightarrow{\partial}_{k_b}}$, in momentum space as
\begin{align}
 (i\omega_n -\frac{1}{2}\partial_T + \mu - H_{\bm{k}}-\Sigma(\bm{k},\omega_n))\star G'(\bm{k}, \omega_n) = 1,
\end{align}
so that the grand potential has both an explicit $\bm{B}$-dependence from the noncommutative gradient expansion and an implicit $\bm{B}$-dependence through the field-induced corrections to $G$ and $\Sigma$. In the presence of magnetic field, $G$ and $\Sigma$ can be expressed as the EM-gauge covariant form $\mathcal{F}(\tau_1,r_1;\tau_2,r_2)=e^{iq\int_{r_1}^{r_2}A(r')\cdot dr'}\mathcal{F}'(\tau_1-\tau_2,r_1-r_2)$. In terms of $G'$, the Luttinger-Ward functional can generally be
written as $\Phi[G]=\Phi'[G';\bm{B}]$, which may retain an explicit
$B$ dependence through magnetic-flux factors. Since the skeleton diagrams of single-site DMFT are spatially local
and enclose no magnetic flux,
one can obtain $(\frac{\partial\Phi'}{\partial \bm{B}})_{G'}=0$.
We assume this no-flux property in the following derivation. 

One can expand $G'$ and $\Sigma'$ as $G'(\omega_n,\bm{k})=\sum_{l=0}^{\infty} B^lG'^{(l)}(\omega_n,\bm{k})$ and $\Sigma '(\omega_n,\bm{k})=\sum_{l=0}^{\infty} B^l \Sigma'^{(l)}(\omega_n,\bm{k})$. Keeping only terms linear in $\bm{B}$, the trace-log contribution of grand potential, $\Omega$, separates into a part proportional to $\Sigma'^{(1)}G'^{(0)}$
and a part generated by the first-order Moyal-gradient term, proportional to the zero-field velocity operator $v_a^{(0)}=\partial_{k_a}H_{n,\bm{k}}^{(0)}$ with $H_{n,\bm{k}}^{(0)}=H_{\bm{k}}+\Sigma'^{(0)}(\bm{k},\omega_n)$. Under the no-flux condition, the linear contribution from 
$-T\mathrm{Tr}(\Sigma G)+\Phi'[G';\bm{B}]$ exactly cancels the $\Sigma'^{(1)}G'^{(0)}$
 component as a consequence of the stationarity of the Luttinger–Ward functional. Therefore, within single-site DMFT, the orbital magnetization is controlled entirely by zero-field quantities and can be written as
 \begin{widetext}
 \begin{align}
     M^\lambda=-i\frac{e}{2}\epsilon_{\mu\nu\lambda}\sum_n\int\frac{d^2k}{(2\pi)^2}\int_0^\infty dz\,\mathrm{Tr}\left[\frac{1}{\beta (i\omega_n+H_{n,\bm{k}}^{(0)})+z}(\partial_{k_\mu} H_{n,\bm{k}}^{(0)})\partial_{k_\nu} \left(\frac{1}{\beta (i\omega_n+H_{n,\bm{k}}^{(0)})+z}\right)\right].\label{eq:orbmag_new}
 \end{align}   
 \end{widetext}

The advantage of this formula is that only a single DMFT loop is required for a fixed temperature and chemical potential, which substantially reduces the computational cost. An additional advantage is that, owing to the stationarity of the thermodynamic potential, no vertex corrections arise in this formulation of the orbital magnetization (see Appendix~\ref{appendix:B} for a detailed discussion). For the magnetization-current contribution to the ANC, we therefore use Eq.~\eqref{eq:orbmag_new} throughout this study.

\subsection{Numerical implementation details}
In this paper, we use intermediate representation (IR) basis and sparse sampling techniques \cite{IR_basis_1,IR_basis_2,IR_basis_3,IR_basis_4,sparse_ir_1,sparse_ir_2} to reduce the computational cost of the summation over Matsubara frequencies (see Appendix~\ref{appendix:D} for details). For analytic continuation of correlation functions, Pad\'{e} approximation is used. We note that the same kind of the procedure has already been applied for longitudinal conductivity calculation in Ref.~\cite{Namerikawa}.

As for the implementation of orbital magnetization calculation, the order of summation is important to reduce the numerical error. In this study, since we use IR basis instead of direct Matsubara summation, the cutoff of IR basis leads the numerical error. To minimize this numerical error, Matsubara summation should follow the integration of momentum $\bm{k}$ and the variable $z$.

\section{\label{sec:Haldane-Hubbard}Model and Method}
\subsection{Haldane-Hubbard model}
\begin{figure}[t]
    \centering
    \includegraphics[width=\linewidth]{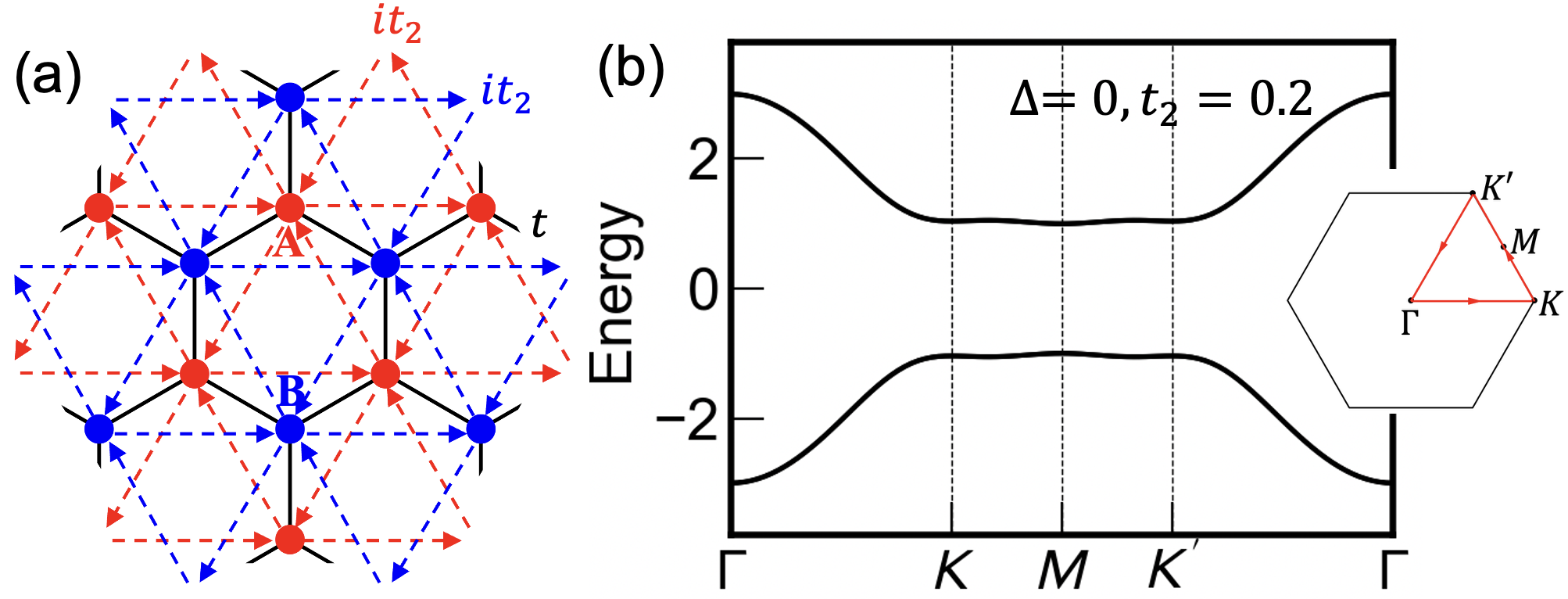}
    \caption{(a) Haldane-Hubbard model defined on the honeycomb lattice. Red (blue) dots represent sublattice A (B). Black solid lines indicate NN hoppings between different sublattices. Dotted arrows show NNN hoppings with the arrow direction being the sign of complex hopping. (b) The band structure of the Haldane-Hubbard model in the noninteracting limit. $\Delta=0$ and $t_2=0.2$ are used here. The inset shows the first Brillouin zone corresponding to the honeycomb lattice (a). }
    \label{fig:FIG1}
\end{figure}
As a simplest model for testing our calculation method, we chose the Haldane-Hubbard model \cite{Haldane-Hubbard} whose Hamiltonian is defined by Eq. \eqref{eq:Haldane-Hubbard}.
\begin{align}
    H=&\Delta\sum_{i,\sigma}(-1)^{\tau_i}c^\dag_{i\sigma}c_{i\sigma}+t\sum_{\ev{ij},\sigma}(c^\dag_{i\sigma}c_{j\sigma}+\mathrm{h.c.})-\mu\sum_{i,\sigma}n_{i\sigma}\nonumber\\
    &+t_2\sum_{\ev{\ev{ij}},\sigma} (ic^\dag_{i\sigma}c_{j\sigma}+\mathrm{h.c.})+U\sum_{i}(n_{i\uparrow}-\frac{1}{2})(n_{i\downarrow}-\frac{1}{2}),
    \label{eq:Haldane-Hubbard}
\end{align}
where $c^\dag_{i\sigma}$, $c_{i\sigma}$ and $n_{i\sigma}\equiv c^\dag_{i\sigma}c_{i\sigma}$ is the creation, annihilation and particle number operator of an electron with spin $\sigma$ on site $i$, respectively [Fig.~\ref{fig:FIG1}(a)]. $\mu$ is a chemical potential. $\tau_i=1,2$ labels the degree of freedom of the sublattices $A$ and $B$, respectively. $\Delta$ represents an onsite potential with opposite signs on site $A$ and $B$. $t$ and $t_2$ are the parameters of nearest-neighbor (NN) and next-nearest-neighbor (NNN) hopping. $\ev{ij}$ and $\ev{\ev{ij}}$ run over all NN and NNN bonds.

The reason of selecting this model is that the Haldane model \cite{Haldane} is a minimal model for finite intrinsic anomalous Hall effect. We take this model with spin degree of freedom in order to consider the onsite Hubbard interaction. In this model, time-reversal symmetry is broken due to the complex NNN hopping term, which is suitable for toy model of magnetic materials.

Here, we mention the basic properties of this model at the noninteracting limit ($U=0$).
The energy levels of K and K' points are as
\begin{equation}
E_{\bm{k}}=\pm 
    \left\{
        \begin{aligned}
            &\Delta-3\sqrt{3}t_2\quad(K)\\
            &\Delta+3\sqrt{3}t_2\quad(K').
        \end{aligned}
    \right.
\end{equation}
When $\abs{\Delta}<\abs{3\sqrt{3}t_2}$, band inversion occurs and the system becomes topological with Chern number $C=2$. In this paper, we set $\Delta=0$ so that sublattice $A$ is equivalent to $B$ for simplicity. In this case, the gap size is only determined by $t_2$ and $U$. Throughout this paper, we set $t=1$ and $t_2=0.2$, and $U$ and $k_BT$ are expressed in units of $t$. Figure~\ref{fig:FIG1}(b) shows the band structure of the Haldane-Hubbard model in the noninteracting limit.

First, we check whether our calculation method can reproduce the results obtained by Eqs.~\eqref{eq:AHE} and \eqref{eq:ANE} in the noninteracting limit. Then, we see how electron correlation affects AHC and ANC. Here, we note that the Haldane-Hubbard model was investigated in terms of its ground states in previous works \cite{Haldane-Hubbard,Haldane-Hubbard_1,Haldane-Hubbard_2,Haldane-Hubbard_CPA,extended_Haldane-Hubbard,ionic_Haldane_Hubbard}. We also checked the consistency with those works.

\subsection{\label{sec:DMFT}DMFT calculation}

For evaluating the self-energy, we adopt single-site DMFT with the finite-temperature exact diagonalization (ED) solver throughout this work. For clear visualization of quantities on real frequency axis such as spectral function $A(\bm{k},\omega)=-\frac{\hbar}{\pi}\Im G(\bm{k},\omega)$, we use IR basis and sparse sampling method \cite{IR_basis_1,IR_basis_2,IR_basis_3,IR_basis_4,sparse_ir_1,sparse_ir_2}. IR basis acts as a filter of discretization error of self-energy in ED solver \cite{ED_IR}. In computing DOS and spectral function, the analytic continuation of self-energy was carried out using sparse modeling method \cite{IR_basis_1}.

In the Haldane-Hubbard model, we solve two different impurity models defined on two sublattices simultaneously at each iteration step. In DMFT loop, we always allow the symmetry breaking between sublattices $A$ and $B$, so that the system can possess antiferromagnetic order. Previous works suggest that Paramagnetic (PM) - Antiferromagnetic (AFM) phase transition is close to the topological transition between Chern insulator (CI) - Mott insulator (MI) \cite{Haldane-Hubbard,Haldane-Hubbard_1,Haldane-Hubbard_2}.

The DMFT calculations were performed using the open-source software package DCore~\cite{DCore}. We used five bath sites to represent the bath Green’s function. The $k$-mesh used in the Haldane-Hubbard model is $301\times 301$ throughout this paper. As mentioned in the previous work \cite{Haldane-Hubbard}, the topological transition is the first-order transition. Therefore, around the topological transition point, hundreds iterations are needed to reach the convergence. Away from those regions, tens iterations are sufficient for the convergence.

\section{\label{sec:Result}Results and Discussion}
\subsection{\label{sec:DMFT_result} DMFT calculations result}
\begin{figure*}
    \centering
    \includegraphics[width=\linewidth]{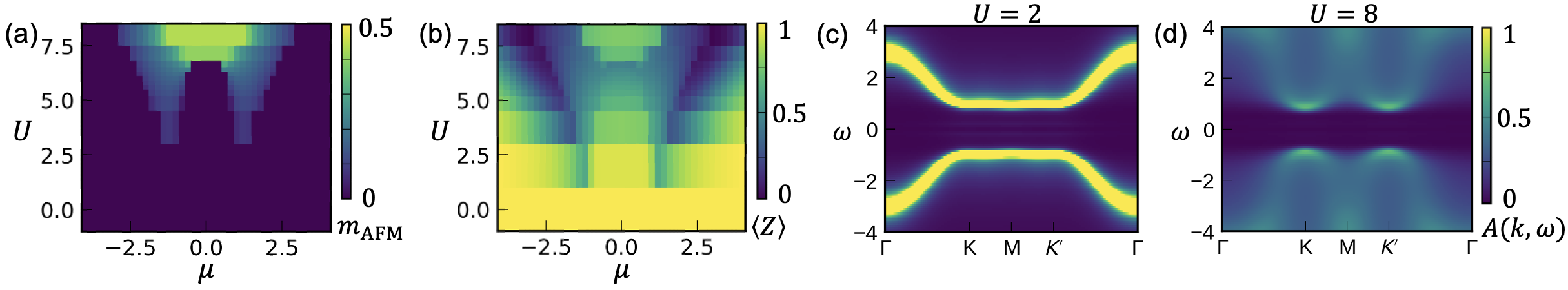}
    \caption{DMFT calculation results of the Haldane-Hubbard model. All results are obtained at $k_BT=0.01$. (a) Antiferromagnetic order parameter, $m_{\mathrm{AFM}}$, defined as the expectation value of the staggered spin magnetization, $m_{\mathrm{AFM}}\equiv\frac{\langle S_A\rangle-\langle S_B\rangle}{2}$, for various $\mu$ and $U$. Antiferromagnetic transition occurred around $U=6.6$. (b) Renormalization factor, $Z$, for various $\mu$ and $U$. In the antiferromagnetic ordered phase, we take the average of renormalization factors of two sublattices. (c,d) Spectral function $A(\bm{k},\omega)$ at $\mu=0$ for $U=2,8$, respectively.}
    \label{fig:FIG2}
\end{figure*}

Figure~\ref{fig:FIG2} shows the DMFT calculation results of the Haldane-Hubbard model. The antiferromagnetic transition occurred around $U=6.6$ at half-filling [Fig.~\ref{fig:FIG2}(a)], which is consistent with previous works\cite{Haldane-Hubbard,Haldane-Hubbard_1}. According to the renormalization factor estimated from $Z^{-1}=1-\Im \frac{\Sigma(i\omega_0)-\Sigma(-i\omega_0)}{2\omega_0}$, where $\omega_0$ is the lowest fermionic Matsubara frequency, the band renormalization due to electron correlation effects can be captured in this calculation [Fig.~\ref{fig:FIG2}(b)]. Figures~\ref{fig:FIG2}(c) and (d) show the spectral functions $A(\bm{k},\omega)$ at half-filling for $U=2,8$, respectively. In the weakly correlated regime ($U=2$), the main effect of electron correlation is band renormalization, whereas a Mott gap develops in the strongly correlated regime ($U=8$).

\subsection{\label{sec:Non_interacting_result}AHC and ANC for the noninteracting limit}
We first check the consistency between the Bloch-wavefunction-based method, Eqs.~\eqref{eq:AHE} and \eqref{eq:ANE}, and our Green's-function-based method, Eqs.~\eqref{eq:sigma_Green} and \eqref{eq:alpha_Green}, in the noninteracting limit.

\begin{figure*}
    \centering
    \includegraphics[width=0.95\linewidth]{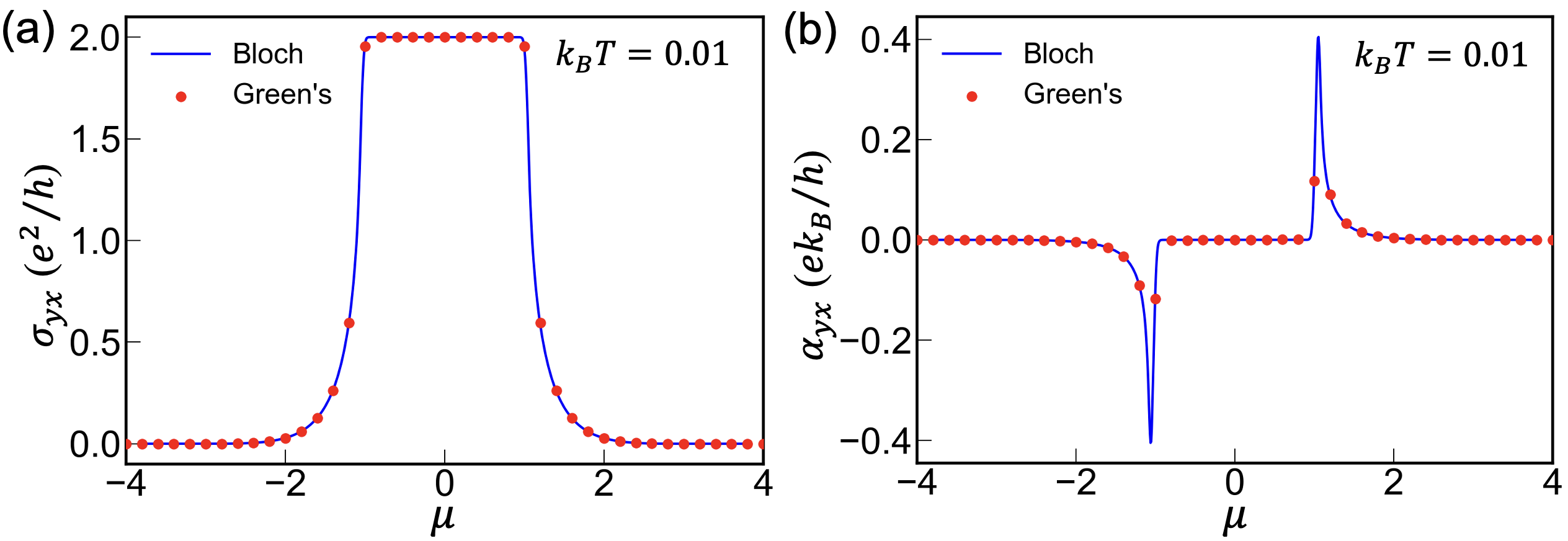}
    \caption{The chemical potential dependence of (a) AHC and (b) ANC, respectively. All the results are obtained at $k_BT=0.01$. Blue solid line shows the results obtained by Bloch-wavefunction-based method, while red dots represent the results obtained by Green's-function-based method.}
    \label{fig:FIG3}
\end{figure*}

Figures~\ref{fig:FIG3}(a) and (b) show the chemical potential dependence of $\sigma_{\mu\nu}$ and $\alpha_{\mu\nu}$ at $k_BT=0.01$, respectively. The results obtained from the Bloch-wavefunction-based and Green's-function-based methods agree quantitatively well. At the gap around $\mu=0$, $\sigma_{\mu\nu}$ is quantized reflecting the Chern number $C=2$. On the other hand, $\alpha_{\mu\nu}$ is zero at the gap and proportional to chemical potential derivative of $\sigma_{\mu\nu}$ at the gapless region, which reflects the so-called Mott relation.
Here, we note that the magnetization current contribution is important to reproduce the chemical dependence of $\alpha_{\mu\nu}$ in our Green's-function-based method (see Appendix~\ref{appendix:A} for the details).

\subsection{\label{sec:AHC_result}AHC and ANC with interaction}
\begin{figure*}
    \centering
    \includegraphics[width=0.95\linewidth]{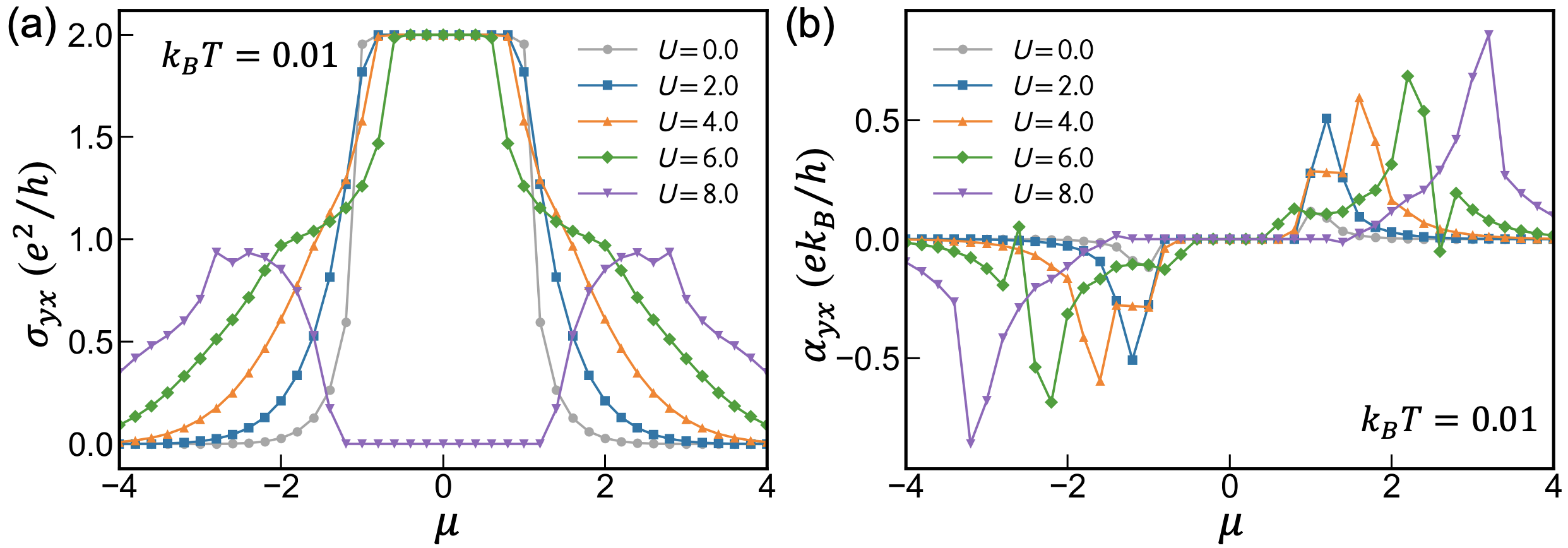}
    \caption{The chemical potential dependence of (a) AHC and (b) ANC for $U=2,4,6,8$, respectively. All the results are obtained at $k_BT=0.01$. In the Mott phase, $\sigma_{yx}$ becomes $0$, which reflects the Chern number $C=0$. For $\alpha_{yx}$, large enhancement was observed at correlated regions.}
    \label{fig:Fig4}
\end{figure*}
Next, we apply Green's-function-based method combined with DMFT to AHC and ANC calculation with finite $U$. Figure~\ref{fig:Fig4}(a) shows the chemical potential dependence of $\sigma_{yx}$ for $U=2,4,6,8$. In the Mott regime ($U=8$), $\sigma_{yx}$ around the Mott gap becomes zero. This reflects the Chern number $C=0$ in the Mott region, which is consistent with previous works \cite{Haldane-Hubbard}. Even in the Mott regime, we can observe finite $\sigma_{yx}$ where there is no antiferromagnetic ordering.

Figure~\ref{fig:Fig4}(b) shows the chemical potential dependence of $\alpha_{yx}$ for $U=2,4,6,8$. Comparing with the DMFT results of renormalization factor (Fig.~\ref{fig:FIG2}(b)), large enhancement of $\alpha_{yx}$ corresponds to the strong band renormalization due to electron correlation. This result indicates that the conventional theoretical analysis for experimental observation of $\alpha_{yx}$ - considering the band renormalization effect to explain the quantitative disagreement between theory and experiment - seems reasonable. On the other hand, at strongly correlated region, Mott relation, $\alpha_{yx}\propto-\frac{\partial\sigma_{yx}}{\partial\mu}$, appears to break down. From the chemical potential dependence of $\sigma_{yx}$ for $U=8$, $\frac{\partial\sigma_{yx}}{\partial\mu}$ is expected to change sign around $\mu=\pm 3$. However, $\alpha_{yx}$ of $U=8$ does not. 

However, previous study has theoretically shown that, for longitudinal transport, the Jonson-Mahan relation holds in the presence of local electron correlations, leading to the Sommerfeld-Bethe relations \cite{heat_current_op}. The Mott relation can then be obtained as the low-temperature expansion of the Sommerfeld-Bethe relations. Whether an analogous argument remains valid for topological transverse transport is not obvious. In particular, it is nontrivial whether the Mott relation between AHC and ANC survives in the presence of strong local electron correlations. In the next section, we examine this issue in detail and discuss its connection to the apparent breakdown of the Mott relation observed above in the strongly correlated regime.

\subsection{\label{sec:Mott_relation}Mott relation in strongly correlated systems}
\begin{figure*}
    \centering
    \includegraphics[width=\textwidth]{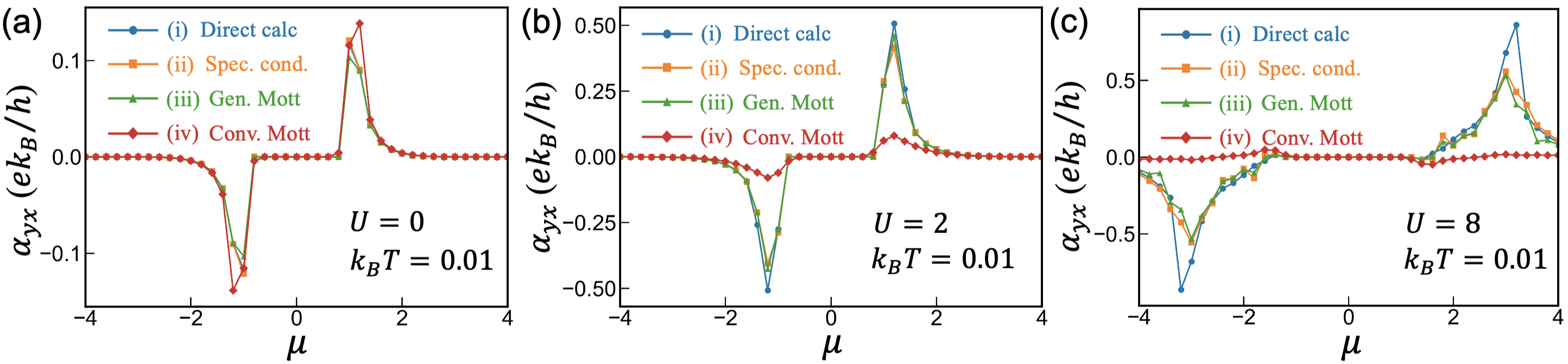}
    \caption{Numerical comparison of four different approaches, (i) the direct calculation using our Green’s-function-based formulation [Eq.~\eqref{eq:alpha_Green}], (ii) the spectral-conductivity-based calculation using the Sommerfeld-Bethe relation [Eq.~\eqref{eq:ANC_spectral}], (iii) the generalized Mott relation involving the energy derivative of the spectral Hall conductivity [Eq.~\eqref{eq:true_Mott}], and (iv) the conventional Mott relation involving the chemical-potential derivative of the AHC [Eq.~\eqref{eq:conv_Mott}], for the anomalous Nernst conductivity,
$\alpha_{yx}$, in the Haldane-Hubbard model:
(a) $U=0$, (b) $U=2$, and (c) $U=8$.}
    \label{fig:Fig5}
\end{figure*}
As discussed in the previous section, the conventional low-temperature Mott relation,
\begin{align}
\alpha_{yx}\simeq-\frac{\pi^2 k_{\rm B}^2T}{3e}\frac{d \sigma_{yx}}{d\mu},
\label{eq:conv_Mott}
\end{align}
appears to break down in the strongly correlated regime. In particular, although the chemical-potential derivative of $\sigma_{yx}$ changes its sign for $U=8$, the corresponding sign change is not observed in $\alpha_{yx}$. However, this apparent violation does not necessarily imply a breakdown of the Mott relation itself. Rather, one has to distinguish the chemical-potential derivative of the dc conductivity from the energy derivative of the spectral conductivity.

Using the spectral Hall conductivity, which can be calculated as
\begin{align}
    s_{yx}&(\epsilon;\mu,T)=\frac{e^2\hbar}{\pi VN}\int_{-\infty}^\epsilon d\epsilon' \nonumber\\
    &\sum_{\bm{k}}\Im {\rm Tr}[\hat{v}_{\bm{k}}^y\frac{\partial G^R(\bm{k},\epsilon',\mu;T)}{\partial\epsilon'}\hat{v}_{\bm{k}}^x\Im G^R(\bm{k},\epsilon',\mu;T)\nonumber\\
    &-\hat{v}_{\bm{k}}^x\frac{\partial G^R(\bm{k},\epsilon',\mu;T)}{\partial\epsilon'}\hat{v}_{\bm{k}}^y\Im G^R(\bm{k},\epsilon',\mu;T)],
\end{align}
the AHC can be written as
\begin{align}
\sigma_{yx}(\mu,T)
&=\int_{-\infty}^{\infty}d\epsilon\left(-\frac{\partial f(\epsilon)}{\partial\epsilon}\right)s_{yx}(\epsilon;\mu,T)
\label{eq:AHC_spectral}.
\end{align}
If the Sommerfeld-Bethe relation between the AHC and ANC holds, the ANC can further be written in the following form
\begin{align}
\alpha_{yx}(\mu,T)
&=-\frac{1}{eT}\int_{-\infty}^{\infty}d\epsilon\epsilon\left(-\frac{\partial f(\epsilon)}{\partial\epsilon}\right)s_{yx}(\epsilon;\mu,T).
\label{eq:ANC_spectral}
\end{align}
The Sommerfeld-Bethe relation is known to hold for longitudinal responses in the presence of local electron correlations~\cite{heat_current_op}, and it is also known to hold for transverse responses in the absence of electron correlations~\cite{Hall_Nernst_SB}. In contrast, its validity for transverse responses in the presence of electron correlations is not a priori obvious.
If Eq.~\eqref{eq:ANC_spectral} holds, applying the Sommerfeld expansion to Eq.~\eqref{eq:ANC_spectral} yields
\begin{align}
\alpha_{yx}\simeq-\frac{\pi^2 k_{\rm B}^2T}{3e}\left.\frac{\partial s_{yx}(\epsilon;\mu,T=0)}{\partial\epsilon}\right|_{\epsilon=0}+O(T^3).
\label{eq:true_Mott}
\end{align}
Thus, the quantity that fundamentally enters the Mott relation is the energy derivative of the spectral Hall conductivity at the Fermi level,
$\left.\frac{\partial s_{yx}(\epsilon;\mu,T=0)}{\partial\epsilon}\right|_{\epsilon=0}$, rather than the chemical-potential derivative of the dc Hall conductivity,
$d\sigma_{yx}/d\mu$.

From Eq.~\eqref{eq:AHC_spectral}, one obtains
\begin{align}
\frac{d \sigma_{yx}(\mu,T=0)}
{d\mu}=
\frac{\partial s_{yx}(\epsilon=0;\mu,T=0)}
{\partial\mu}.
\label{eq:spectral_derivative}
\end{align}
Since $s_{yx}$ depends only on $\epsilon+\mu$ in the noninteracting limit, one can obtain $\frac{\partial s_{yx}(\epsilon=0;\mu,T=0)}
{\partial\mu}=\frac{\partial s_{yx}(\epsilon=0;\mu,T=0)}{\partial\epsilon}$, so that Eq.~\eqref{eq:true_Mott} reduces to Eq.~\eqref{eq:conv_Mott}. On the other hand, the chemical-potential derivative of the dc Hall conductivity does not, in general, represent the energy derivative entering the Mott relation in an interacting system. This distinction becomes particularly important in the strongly correlated regime, where the chemical-potential dependence of the self-energy is pronounced. Therefore, an apparent failure of Eq.~\eqref{eq:conv_Mott} does not necessarily imply a breakdown of the underlying Mott relation, Eq.~\eqref{eq:true_Mott}.

Figure~\ref{fig:Fig5} compares four different approaches to evaluating the ANC, $\alpha_{yx}$: (i) the direct calculation using our Green’s-function-based formulation [Eq.~\eqref{eq:alpha_Green}], (ii) the spectral-conductivity-based calculation using the Sommerfeld-Bethe relation [Eq.~\eqref{eq:ANC_spectral}], (iii) the generalized Mott relation involving the energy derivative of the spectral Hall conductivity [Eq.~\eqref{eq:true_Mott}], and (iv) the conventional Mott relation involving the chemical-potential derivative of the AHC [Eq.~\eqref{eq:conv_Mott}].
For all values of $U$, the approach (i), Eq.~\eqref{eq:alpha_Green}, agrees with the approaches (ii), Eq.~\eqref{eq:ANC_spectral}, and (iii), Eq.~\eqref{eq:true_Mott}. As shown in Fig.~\ref{fig:Fig5}(a), the approach (iii), Eq.~\eqref{eq:true_Mott}, reduces to the approach (iv), Eq.~\eqref{eq:conv_Mott}, at $U=0$. On the other hand, Figs.~\ref{fig:Fig5}(b,c) show that the approach (iv), Eq.~\eqref{eq:conv_Mott}, does not match with others when considering the electron correlation. In particular, the approach (iv), Eq.~\eqref{eq:conv_Mott}, predicts the opposite sign of $\alpha_{yx}$ at $U=8$, because self-energy has strong $\mu$ dependence due to AFM order at $U=8$. This supports that the approach (iv), Eq.~\eqref{eq:conv_Mott}, does not hold in strongly correlated systems but the approach (iii), Eq.~\eqref{eq:true_Mott}, does. In other words, this suggests that the Sommerfeld-Bethe relation remains valid for the transverse response in the presence of local electron correlations. Therefore, when discussing the Mott relation based on experimental measurements of the AHC and ANC \cite{Mott_LaCoO}, particularly in strongly correlated materials, it is essential to use the generalized Mott relation, Eq.~\eqref{eq:true_Mott}, rather than the conventional form, Eq.~\eqref{eq:conv_Mott}, which is commonly employed for noninteracting systems. 

We also note that the recent DFT+DMFT study~\cite{DFT_DMFT_AHE} has evaluated the anomalous thermoelectric response from the conventional Mott relation by varying the chemical potential of a fixed DMFT-derived quasiparticle Hamiltonian, thereby effectively neglecting the chemical-potential dependence of the self-energy. Such an approximation is justified when the self-energy varies only weakly over the relevant range of chemical potential. More generally, however, when this dependence becomes appreciable, the DMFT problem should in principle be solved independently at each chemical potential, and the ANC should be evaluated either directly within our formalism or through the generalized Mott relation, Eq.~\eqref{eq:true_Mott}.

\section{\label{sec:conclusion}Conclusions and outlook}
In summary, we developed the Green's-function-based method for the intrinsic AHC and ANC. Especially for the calculation of the ANC, the magnetization current contribution, which corresponds to finite-temperature orbital magnetization, is important. In this paper, we used the Green's-function-based formula of finite-temperature orbital magnetization proposed in Ref.~\cite{Orbital_magnetization_new}, which significantly reduces the computational costs compared with the conventional formulation. Thanks to this new formulation, one can calculate the ANC including electron correlation effects within the local approximation of the self-energy.

Our developed Green's-function-based method can capture the essence of electron correlation effects on intrinsic topological transport properties in systems with broken time-reversal symmetry. This new calculation framework will broaden the range of materials accessible to first-principles calculations. The conventional theoretical analysis for the experimental values of the AHC and ANC is conducted by calculating in the noninteracting limit and considering only the uniform band renormalization as electron correlation effects. In particular, the ANC is often estimated from the chemical potential derivative of the AHC. Our results indicate that such a conventional approach seems invalid in strongly correlated regions. The relation between the ANC and the AHC should be discussed on the basis of the generalized Mott relation, which provides a more appropriate framework in the presence of strong electron correlations. Considering the result that the ANC is enhanced in the strongly correlated regime, there is potential to realize a strong-correlation-driven enhancement of ANC in real materials.

From the model calculation point of view, this calculation method also gives us the information of quantum geometry, especially Berry curvature, in correlated regime over arbitrary temperature range. Conventional theoretical model calculations have focused on ground state properties such as Chern number to get the information of electron correlation effects on topological properties. Our calculation method gives us the finite-temperature properties of the interplay between electron correlation and band topology.

For future work, we expect this calculation method to be applied to real correlated materials combining with density functional theory (DFT) and Wannier interpolation techniques. Another future direction is the application for disordered systems. If the vertex correction term is properly considered, our calculation method should be extended into disordered systems straightforwardly combined with coherent potential approximation~\cite{CPA_1,CPA_2}. 

\begin{acknowledgments}
We thank Shota Namerikawa and Daiki Sasamoto for fruitful discussions and comments. This work was supported by JST-Mirai Program Grant No. JPMJMI20A1, JST-ASPIRE Grant Nos. JPMJAP2317 and JPMJAP2512, JSPS KAKENHI Grant Nos. JP23H04869
and JP26K00652, and Center for Science and Innovation in Spintronics (CSIS), Tohoku University. T.M. acknowledges support from GP-SPIN at Tohoku University.
\end{acknowledgments}

\appendix

\section{\label{appendix:Bloch}Conventional Bloch-band formulation of AHC and ANC}
Usual calculation flow of AHC and ANC is as follows. First, Berry curvature with dense $k$-mesh is calculated by density functional calculation theory (DFT) calculation and Wannier interpolation. Once Berry curvature is obtained, the intrinsic contribution of AHC, $\sigma_{\mu\nu}$, and ANC, $\alpha_{\mu\nu}$, can be calculated as
\begin{align}
    \sigma^{\mathrm{int}}_{\mu\nu}&=-\epsilon_{\mu\nu\lambda}\frac{e^2}{\hbar}\sum_{n}\int\frac{d\bm{k}}{(2\pi)^3}\Omega_{n,\lambda}(\bm{k})f_{n\bm{k}},
    \label{eq:AHE}\\
    \alpha^{\mathrm{int}}_{\mu\nu}&=-\epsilon_{\mu\nu\lambda}\frac{e}{T\hbar}\sum_{n}\int\frac{d\bm{k}}{(2\pi)^3}\Omega_{n,\lambda}(\bm{k})(\epsilon_{n\bm{k}}-\mu)g_{n\bm{k}},
\label{eq:ANE}
\end{align}
where $e$, $\hbar$, $\epsilon_{n\bm{k}}$, $\mu$, $f_{n\bm{k}}$, $\Omega_{n,\lambda}(\bm{k})$ and $\epsilon_{\mu\nu\lambda}$ are the elementary charge with a negative sign, the reduced Planck constant, the band energy with the band index, $n$, and the wave vector, $\bm{k}$, the chemical potential, the Fermi-Dirac distribution function, $\lambda$ component of the Berry curvature and the Levi-Civita symbol, respectively. $g_{n\bm{k}}$ follows the formula $g_{n\bm{k}}=f_{n\bm{k}}+\frac{k_\mathrm{B}T}{\epsilon_{n\bm{k}}-\mu}\ln(1+e^{-\frac{(\epsilon_{n\bm{k}}-\mu)}{k_\mathrm{B}T}})$.

\section{\label{appendix:A}Linear response theory for transport coefficients}
\subsection{Time-reversal symmetric case}
In systems where time-reversal symmetry is preserved, the linear response coefficients, $\hat{L}_{ij}$ $(i,j=1,2)$, are given as
\begin{align}
    L_{11}^{\mu\nu}&=\mathscr{L}_{11}^{\mu\nu},\\
    L_{12}^{\mu\nu}&=\mathscr{L}_{12}^{\mu\nu},\\
    L_{21}^{\mu\nu}&=\mathscr{L}_{21}^{\mu\nu},\\
    L_{22}^{\mu\nu}&=\mathscr{L}_{22}^{\mu\nu},
\end{align}
where $\hat{\mathscr{L}}_{ij}$ $(i,j=1,2)$ are calculated from corresponding correlation functions, $\hat{\Phi}_{ij}$ $(i,j=1,2)$, as
\begin{align}
    \mathscr{L}_{ij}^{\mu\nu}=\lim_{\omega\rightarrow 0}\frac{\Phi_{ij}^{\mu\nu}(\hbar\omega+i\delta)-\Phi_{ij}^{\mu\nu}(0)}{i\omega}.    
\end{align}
In this paper, we consider only the onsite Hubbard interaction as the electron-electron interaction. Since the interaction is purely local, the Jonson-Mahan relation is applicable, which relates the heat-current vertex to the electric-current vertex through the corresponding energy factor \cite{linear_response, Johnson_Mahan}. Consequently, the electric- and heat-current correlation functions can be expressed in terms of the single-particle Green's function and the same three-point current vertex. Therefore, the correlation functions $\hat{\Phi}_{ij}(i\omega_\lambda)$ $(i,j=1,2)$ are given by
\begin{widetext}
\begin{align}
    &\Phi_{11}^{\mu\nu}(i\omega_\lambda)\nonumber\\&=\frac{1}{V}\lim_{q\rightarrow 0}\int_0^\beta d\tau \ev{T_\tau \hat{j}_{\bm{q}}^\mu(\tau)\hat{j}_{\bm{-q}}^\nu(0)}e^{i\omega_\lambda\tau}=-\frac{e^2k_BT}{V}\sum_{\bm{k},n}\mathrm{Tr}[\hat{v}_{\bm{k}}^\mu G(\bm{k},i\epsilon_n) \hat{\Lambda}_{\bm{k}}^\nu(i\epsilon_n,i\epsilon_n-i\omega_\lambda) G(\bm{k},i\epsilon_n-i\omega_\lambda)],\label{eq:Phi_11}\\
    &\Phi_{12}^{\mu\nu}(i\omega_\lambda)\nonumber\\&=\frac{1}{V}\lim_{q\rightarrow 0}\int_0^\beta d\tau \ev{T_\tau \hat{j}_{\bm{q}}^\mu(\tau)\hat{j}_{Q\bm{-q}}^\nu(0)}e^{i\omega_\lambda\tau}=-\frac{ek_BT}{V}\sum_{\bm{k},n}(i\epsilon_n-\frac{i\omega_\lambda}{2})\mathrm{Tr}[\hat{v}_{\bm{k}}^\mu G(\bm{k},i\epsilon_n) \hat{\Lambda}_{\bm{k}}^\nu(i\epsilon_n,i\epsilon_n-i\omega_\lambda) G(\bm{k},i\epsilon_n-i\omega_\lambda)],\label{eq:Phi_12}\\
    &\Phi_{21}^{\mu\nu}(i\omega_\lambda)\nonumber\\&=\frac{1}{V}\lim_{q\rightarrow 0}\int_0^\beta d\tau \ev{T_\tau \hat{j}_{Q\bm{q}}^\mu(\tau)\hat{j}_{\bm{-q}}^\nu(0)}e^{i\omega_\lambda\tau}=-\frac{ek_BT}{V}\sum_{\bm{k},n}(i\epsilon_n-\frac{i\omega_\lambda}{2})\mathrm{Tr}[\hat{v}_{\bm{k}}^\mu G(\bm{k},i\epsilon_n) \hat{\Lambda}_{\bm{k}}^\nu(i\epsilon_n,i\epsilon_n-i\omega_\lambda) G(\bm{k},i\epsilon_n-i\omega_\lambda)],\\
    &\Phi_{22}^{\mu\nu}(i\omega_\lambda)\nonumber\\&=\frac{1}{V}\lim_{q\rightarrow 0}\int_0^\beta d\tau \ev{T_\tau \hat{j}_{Q\bm{q}}^\mu(\tau)\hat{j}_{Q\bm{-q}}^\nu(0)}e^{i\omega_n\tau}=-\frac{k_BT}{V}\sum_{\bm{k},n}(i\epsilon_n-\frac{i\omega_\lambda}{2})^2\mathrm{Tr}[\hat{v}_{\bm{k}}^\mu G(\bm{k},i\epsilon_n) \hat{\Lambda}_{\bm{k}}^\nu(i\epsilon_n,i\epsilon_n-i\omega_\lambda) G(\bm{k},i\epsilon_n-i\omega_\lambda)],
\end{align}
\end{widetext}
where $\hat{\bm{j}}$, $\hat{\bm{j}}_Q$, $\hat{\bm{v}}_{\bm{k}}$ and $\hat{\bm{\Lambda}}_{\bm{k}}$ are electric current operator, heat current operator, bare velocity operator and three-point vertex, respectively.
Here, we note that if one includes other types of interaction such as inter-site-Hubbard interaction or phonon degree of freedom, these contributions to correlation functions are not in the above formalism \cite{heat_current_op}. One has to calculate these contributions separately.

\subsection{Time-reversal symmetry broken case}
Here, we explain how $\hat{L}_{ij}$ is modified by the time-reversal symmetry breaking based on Ref.~\cite{Energy_magnetization, Koyama}. 

First, consider a system in equilibrium in the absence of external fields. In this case, the divergences of the expectation values of the electric- and heat-current densities vanish as $\nabla\cdot\ev{\bm{j}(\bm{r})}=0$ and $\nabla\cdot\ev{\bm{j_Q}(\bm{r})}=0$, but rotational currents are not prohibited. When time-reversal symmetry is broken, such rotational currents are generated by the corresponding magnetization contribution. Therefore, orbital magnetization, $M_{12}^{\lambda}$, and heat magnetization, $M_{22}^{\lambda}$ ($\lambda=x,y,z$), can be defined as $\ev{j^\mu}=\epsilon_{\mu\nu\lambda}\partial_{\nu} M_{12}^{\lambda}$ and $\ev{j_Q^\mu}=\epsilon_{\mu\nu\lambda}\partial{_\nu} M_{22}^{\lambda}$, where $\epsilon_{\mu\nu\lambda}$ is the Levi-Civita symbol. These definitions of orbital (heat) magnetization, $\bm{M}_{12}$ ($\bm{M}_{22}$), can be identified with their thermodynamic definitions (See Ref. \cite{Energy_magnetization} for the details).

Here, consider the gravitational-field gradient, $\bm{\nabla} \chi$, representing the temperature gradient and focus on the thermoelectric transport. In order to estimate the macroscopic transport current, $\bm{j}_{\mathrm{tr}}$, generated by $\bm{\nabla} \chi$, one has to subtract the rotational currents defined under local equilibrium condition, $\frac{1}{V}\int d\bm{r} \bm{\nabla}\times \bm{M}_{12;\chi}(\bm{r})$, from local currents, $\frac{1}{V}\int d\bm{r} \ev{\bm{j}_{;\chi}(\bm{r})}_{\bm{\nabla}\chi}$, as 
\begin{align}
    \bm{j}_{\mathrm{tr}}=\frac{1}{V}\int d\bm{r} \ev{\bm{j}_{;\chi}(\bm{r})}_{\bm{\nabla}\chi}-\bm{\nabla}\times \bm{M}_{12;\chi}(\bm{r}),
\end{align}
where $\ev{...}_{\bm{\nabla}\chi}$ and $\bm{M}_{12;\chi}$ represent the expectation value and orbital magnetization under $\bm{\nabla}\chi$, respectively.
Within the first order approximation of $\bm{\nabla}\chi$, the first term can be decomposed into two contributions as
\begin{align}
    \frac{1}{V}&\int d\bm{r} \ev{\bm{j}_{;\chi}(\bm{r})}_{\bm{\nabla}\chi}\nonumber\\
    &=\ev{\frac{1}{V}\int d\bm{r}\bm{j}(\bm{r})}_{\bm{\nabla}\chi}+\frac{1}{V}\int d\bm{r} \ev{\bm{j}_{;\chi}(\bm{r})},
\end{align}
where the first contribution corresponds to the Kubo formula. The second contribution, which corresponds to the local equilibrium current, can be further decomposed as
\begin{align}
    \ev{\bm{j}_{;\chi}(\bm{r})}=\bm{\nabla}\times \bm{M}_{12;\chi}(\bm{r})-\bm{M}_{12}(\bm{r})\times\bm{\nabla}\chi.
\end{align}

A similar analysis for the heat current yields the corresponding expression for the heat magnetization, $\bm{M}_{22}$, as 
\begin{align}
    \ev{\bm{j}_{Q;\chi}(\bm{r})}=\bm{\nabla}\times \bm{M}_{22;\chi}(\bm{r})-2\bm{M}_{22}(\bm{r})\times\bm{\nabla}\chi,
\end{align}
(see Ref.~\cite{Koyama} for the details).

As a result, the linear response coefficients, $\hat{L}_{ij}$ ($i,j=1,2$), are expressed as
\begin{align}
    L_{11}^{\mu\nu}&=\mathscr{L}_{11}^{\mu\nu},\\
    L_{12}^{\mu\nu}&=\mathscr{L}_{12}^{\mu\nu}+\epsilon_{\mu\nu\lambda}M_{12}^{\lambda},\\
    L_{21}^{\mu\nu}&=\mathscr{L}_{21}^{\mu\nu}+\epsilon_{\mu\nu\lambda}M_{12}^{\lambda},\\
    L_{22}^{\mu\nu}&=\mathscr{L}_{22}^{\mu\nu}+2\epsilon_{\mu\nu\lambda}M_{22}^{\lambda}.
\end{align}
Here, we note that, by introducing the magnetization current corrections, we recover Onsager relations of these coefficients, $L_{ij}^{\mu\nu}$, such as $L_{11}^{\mu\nu}(M)=L_{11}^{\nu\mu}(-M)$, $L_{12}^{\mu\nu}(M)=L_{21}^{\nu\mu}(-M)$ and $L_{22}^{\mu\nu}(M)=L_{22}^{\nu\mu}(-M)$, where $M$ refers to order parameter breaking time-reversal symmetry.

\begin{widetext}
\section{\label{appendix:B}Vertex corrections}

Here, we discuss the vertex corrections to the
three-point current vertex within single-site DMFT.
Although the irreducible two-particle vertex is local within
DMFT, locality alone does not in general guarantee the absence
of vertex corrections in a multiband system.
For the Haldane-Hubbard model considered here, however,
the threefold rotational symmetry $C_3$ provides an additional
constraint which makes the relevant vertex corrections vanish.
In this section, $\alpha,\beta,\gamma,\delta,\rho,\sigma$ denote the internal degrees of freedom including spin and orbital degrees of freedom. For the Haldane-Hubbard model considered in this work, these indices correspond to the sublattice and spin degrees of freedom.    

\subsection{Three-point vertex within DMFT}
\begin{figure}[H]
    \centering
    \includegraphics[width=0.9\textwidth]{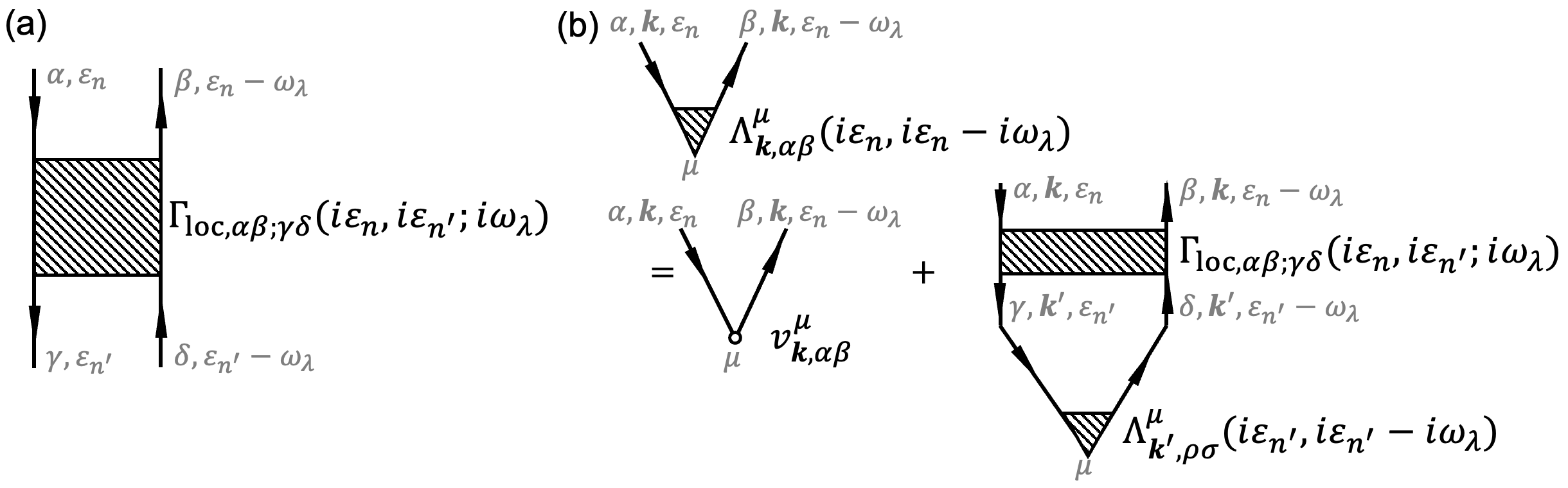}
    \caption{(a) Local four-point irreducible vertex and (b) three-point current vertex, respectively.}
    \label{fig:AppendixB}
\end{figure}
Within single-site DMFT, the particle-hole irreducible vertex is
local. The Bethe-Salpeter equation for the full current vertex
$\Lambda^\mu_{\bm{k},\alpha\beta}$ can therefore be written as

\begin{align}
&\Lambda^\mu_{\bm{k},\alpha\beta}(i\epsilon_n,i\epsilon_n-i\omega_\lambda)\nonumber\\
&=v^\mu_{\bm{k},\alpha\beta}+\frac{k_{\rm B}T}{N}\sum_{n',\bm{k}'}\{\Gamma_{{\rm loc},\alpha\beta;\gamma\delta}(i\epsilon_n,i\epsilon_{n'};i\omega_\lambda)\times G_{\gamma\rho}(\bm{k}',i\epsilon_{n'})\Lambda^\mu_{\bm{k}',\rho\sigma}(i\epsilon_{n'},i\epsilon_{n'}-i\omega_\lambda)G_{\sigma\delta}(\bm{k}',i\epsilon_{n'}-i\omega_\lambda)\},
\label{eq:BSE_vertex}
\end{align}
where $\Gamma_{{\rm loc},\alpha\beta;\gamma\delta}$ is the local irreducible vertex in the particle-hole channel. The corresponding diagrams for $\Gamma_{{\rm loc},\alpha\beta;\gamma\delta}$ and $\Lambda^\mu_{\bm{k},\alpha\beta}$ are shown in Fig.~\ref{fig:AppendixB}. Since $\Gamma_{\rm loc}$ is momentum independent, the second term
on the right-hand side of Eq.~\eqref{eq:BSE_vertex} is also
independent of $\bm{k}$. We can therefore write
\begin{equation}
\Lambda^\mu_{\bm{k},\alpha\beta}(i\epsilon_n,i\epsilon_n-i\omega_\lambda)
=v^\mu_{\bm{k},\alpha\beta}+C^\mu_{\alpha\beta}(i\epsilon_n,i\omega_\lambda),
\label{eq:Gamma_v_C}
\end{equation}
where $C^\mu_{\alpha\beta}$ denotes the vertex correction. Substituting Eq.~\eqref{eq:Gamma_v_C} into
Eq.~\eqref{eq:BSE_vertex}, we obtain
\begin{align}
&C^\mu_{\alpha\beta}(i\epsilon_n,i\omega_\lambda)=k_{\rm B}T\sum_{n'}\Gamma_{{\rm loc},\alpha\beta;\gamma\delta}(i\epsilon_n,i\epsilon_{n'};i\omega_\lambda)
\times
\Bigl[
B^\mu_{\gamma\delta}
(i\epsilon_{n'},i\omega_\lambda)
+
X_{\gamma\delta;\rho\sigma}
(i\epsilon_{n'},i\omega_\lambda)
C^\mu_{\rho\sigma}
(i\epsilon_{n'},i\omega_\lambda)
\Bigr],
\label{eq:C_BSE}
\end{align}
where
\begin{align}
&B^\mu_{\gamma\delta}
(i\epsilon_n,i\omega_\lambda)
\equiv
\frac{1}{N}
\sum_{\bm{k}}
G_{\gamma\rho}(\bm{k},i\epsilon_n)
v^\mu_{\bm{k},\rho\sigma}
G_{\sigma\delta}
(\bm{k},i\epsilon_n-i\omega_\lambda),
\label{eq:B_definition}
\\
&X_{\gamma\delta;\rho\sigma}
(i\epsilon_n,i\omega_\lambda)
\equiv
\frac{1}{N}
\sum_{\bm{k}}
G_{\gamma\rho}(\bm{k},i\epsilon_n)
G_{\sigma\delta}
(\bm{k},i\epsilon_n-i\omega_\lambda).
\label{eq:X_definition}
\end{align}
\end{widetext}
Introducing composite indices as follows,
\begin{align}
    &[\bm{\Gamma}]_{IJ}=k_{\rm B}T\Gamma_{{\rm loc},\alpha\beta;\gamma\delta}(i\epsilon_{n},i\epsilon_{n'};i\omega_\lambda),\\
    &[\bm{X}]_{JK}=\delta_{n'n''}X_{\gamma\delta;\rho\sigma}(i\epsilon_{n},i\omega_\lambda),\\
    &[\bm{C}^\mu]_I=C^{\mu}_{\alpha\beta}(i\epsilon_n,i\omega_\lambda),\\
    &[\bm{B}^\mu]_J=B^{\mu}_{\gamma\delta}(i\epsilon_{n'},i\omega_\lambda),
\end{align}
where $I=(\alpha,\beta,n)$, $J=(\gamma,\delta,n')$ and $K=(\rho,\sigma,n'')$, Eq.~\eqref{eq:C_BSE} can be expressed in
matrix notation as
\begin{equation}
\bm{C}^\mu=\bm{\Gamma} \bm{B}^\mu+\bm{\Gamma} \bm{X} \bm{C}^\mu.
\label{eq:C_matrix}
\end{equation}
Therefore,
\begin{equation}
\left(\bm{1}-\bm{\Gamma}\bm{X}\right)\bm{C}^\mu=\bm{\Gamma} \bm{B}^\mu.
\label{eq:C_matrix2}
\end{equation}
Thus, if $\bm{\Gamma}\bm{B}^\mu=\bm{0}$, the vertex correction $\bm{C}^\mu$ vanishes,
provided that $\bm{1}-\bm{\Gamma X}$ is nonsingular.

\subsection{Vertex correction in the Haldane-Hubbard model}
We next show that $\bm{\Gamma}\bm{B}^\mu$ indeed vanishes as a consequence of the
$C_3$ rotational symmetry of the Haldane-Hubbard model. Let $\hat{R}$ denote the $C_3$ rotation by $2\pi/3$. Under the $C_3$
rotation, the Green's function transforms covariantly in the
orbital space as
\begin{equation}
G(\hat{R}\bm{k},i\epsilon_n)=U_R(\bm{k})G(\bm{k},i\epsilon_n)U_R^\dagger(\bm{k}),
\label{eq:G_C3}
\end{equation}
where $U_R(\bm{k})$ represents the action of the $C_3$ operation on
the orbital degrees of freedom. The velocity operator transforms
as a two-dimensional vector,
\begin{equation}
\hat v^\mu_{\hat{R}\bm{k}}=R_{\mu\nu}U_R(\bm{k})\hat v^\nu_{\bm{k}}U_R^\dagger(\bm{k}).
\label{eq:v_C3}
\end{equation}

Now consider $B^\mu$ in Eq.~\eqref{eq:B_definition}.
Making the change of variables $\bm{k}\rightarrow \hat{R}\bm{k}$ in the momentum summation gives
\begin{align}
\bm{B}^\mu=\frac{1}{N}\sum_{\bm{k}}G(\hat{R}\bm{k},i\epsilon_n)\hat v^\mu_{\hat{R}\bm{k}}G(\hat{R}\bm{k},i\epsilon_n-i\omega_\lambda).
\label{eq:B_rot1}
\end{align}

Using Eqs.~\eqref{eq:G_C3} and \eqref{eq:v_C3}, this quantity transforms as follows under $C_3$,
\begin{align}
    \bm{B}^{\mu}=\frac{1}{N}\sum_{\bm{k}}R_{\mu\nu}U_R(\bm{k})G(\bm{k},i\epsilon_n)\hat{v}^{\nu}_{\bm{k}}G(\bm{k},i\epsilon_n-i\omega_\lambda)U^\dagger_R(\bm{k}).
    \label{eq:B_rot2}
\end{align}

At the level of the full orbital matrix, the unitary matrices
$U_R(\bm{k})$ and $U_R^\dagger(\bm{k})$ cannot in general be
omitted. However, the irreducible vertex in single-site DMFT is
local, and hence only the onsite orbital components of $B^\mu$
enter the Bethe-Salpeter equation. In other words, only the onsite components \(B^\mu_{ss}\) contribute after contraction with the local irreducible vertex. Here, we define the $\gamma=\delta\equiv s$ components of $B^\mu_{\gamma\delta}$ as
\begin{equation}
B_s^\mu\equiv P_s\bm{B}^\mu P_s,
\qquad s=A,B,
\end{equation}
where $P_s$ denote the projector onto sublattice $s=A,B$. Since the
$C_3$ rotation maps each sublattice onto itself, its action within
a given local orbital is represented only by a phase,
\begin{equation}
P_sU_R(\bm{k})=u_s(\bm{k})P_s,
\qquad
|u_s(\bm{k})|=1.
\label{eq:UR_local}
\end{equation}
Therefore, $B^\mu_s$ can be represented as follows,
\begin{align}
&P_sU_R(\bm{k})
\Bigl[
G(\bm{k},i\epsilon_n)
\hat v^\nu_{\bm{k}}
G(\bm{k},i\epsilon_n-i\omega_\lambda)
\Bigr]
U_R^\dagger(\bm{k})P_s
\nonumber\\
&=
P_s
\Bigl[
G(\bm{k},i\epsilon_n)
\hat v^\nu_{\bm{k}}
G(\bm{k},i\epsilon_n-i\omega_\lambda)
\Bigr]
P_s,
\label{eq:UR_cancel}
\end{align}
because the phase factors from $U_R(\bm{k})$ and
$U_R^\dagger(\bm{k})$ cancel.
Therefore, Eq.~\eqref{eq:B_rot2} gives
\begin{equation}
B_s^\mu=R_{\mu\nu}B_s^\nu.
\label{eq:B_vector_local}
\end{equation}
Thus, each local component of $B^\mu$ entering the single-site
DMFT Bethe-Salpeter equation transforms as a two-dimensional
vector under the $C_3$ rotation. 
Explicitly,
\begin{equation}
\begin{pmatrix}
B^x_s\\
B^y_s
\end{pmatrix}
=
\begin{pmatrix}
-\frac{1}{2} & -\frac{\sqrt{3}}{2}\\
 \frac{\sqrt{3}}{2} & -\frac{1}{2}
\end{pmatrix}
\begin{pmatrix}
B^x_s\\
B^y_s
\end{pmatrix}.
\label{eq:B_C3_matrix}
\end{equation}
The only two-dimensional vector invariant under a rotation by
$2\pi/3$ is the zero vector. Therefore,
\begin{equation}
B^x_s=B^y_s=0.
\label{eq:local_B_zero}
\end{equation}
Since the local irreducible vertex couples only to the onsite
components of $\bm{B}^\mu$, Eq.~\eqref{eq:local_B_zero} implies
\begin{align}
    \bm{\Gamma} \bm{B}^\mu=0.
    \label{eq:B_zero}
\end{align}

Substituting Eq.~\eqref{eq:B_zero} into
Eq.~\eqref{eq:C_matrix2}, we obtain
\begin{equation}
\left(\bm{1}-\bm{\Gamma} \bm{X}\right)\bm{C}^\mu=0.
\end{equation}
Assuming that the system is away from a two-particle instability,
this gives
\begin{equation}
\bm{C}^\mu=0.
\label{eq:C_zero}
\end{equation}
Consequently,
\begin{equation}
\Lambda^\mu_{\bm{k},\alpha\beta}(i\epsilon_n,i\epsilon_n-i\omega_\lambda)=v^\mu_{\bm{k},\alpha\beta}.
\label{eq:no_vertex_current}
\end{equation}
Therefore, the vertex corrections to the corresponding correlation functions can be neglected.

\subsection{Vertex correction for Eq.~\eqref{eq:orbmag_new}}
We next discuss why no additional two-particle vertex correction
is required for the orbital magnetization formula Eq.~\eqref{eq:orbmag_new}. This property follows from the stationarity of the
thermodynamic potential with respect to the single-particle
Green's function. The stationarity of the thermodynamic potential originates from the Luttinger-Ward functional adopted in deriving the orbital magnetization formula (See Eq.~\eqref{eq:Luttinger_Ward}). This stationarity is equivalent to the Dyson equation. The orbital magnetization is defined as the derivative of the thermodynamic potential with respect to an external magnetic
field,
\begin{equation}
\bm{M}=-\left.\frac{d\Omega}{d\bm{B}}\right|_{\bm{B}=\bm{0}}.
\label{eq:orbmag_thermodynamic}
\end{equation}
The thermodynamic potential can be regarded as a functional of
the full Green's function and the external magnetic field,
\begin{equation}
\Omega=\Omega[G_{\bm{B}};\bm{B}],
\end{equation}
where $G_{\bm{B}}$ denotes the physical Green's function determined
self-consistently in the presence of $\bm{B}$.
For the physical Green's function, the thermodynamic functional
is stationary,
\begin{equation}
\left.\frac{\delta\Omega[G;\bm{B}]}{\delta G}\right|_{G=G_{\bm{B}}}=0.
\label{eq:Omega_stationary}
\end{equation}
Therefore, taking the total derivative of the thermodynamic potential with respect to $\bm{B}$ gives
\begin{align}
\frac{d\Omega}{d\bm{B}}
=&\left.\frac{\partial\Omega[G;\bm{B}]}{\partial \bm{B}}\right|_{G}
+
\mathrm{Tr}\left[\left.\frac{\delta\Omega[G;\bm{B}]}{\delta G}\right|_{G=G_{\bm{B}}}\frac{d G_{\bm{B}}}{d \bm{B}}\right]\nonumber\\
=&
\left.\frac{\partial\Omega[G;\bm{B}]}{\partial \bm{B}}\right|_{G},
\label{eq:Omega_derivative}
\end{align}
where the second term vanishes owing to
Eq.~\eqref{eq:Omega_stationary}. Consequently, the orbital
magnetization is determined only by the explicit magnetic-field
dependence of the thermodynamic functional,
\begin{equation}
\bm{M}=-\left.\frac{\partial\Omega[G;\bm{B}]}{\partial \bm{B}}\right|_{G=G_{\bm{B}},\,\bm{B}=0}.
\label{eq:orbmag_stationary}
\end{equation}

This stationarity property is directly related to the absence of
an additional vertex correction. Indeed, if the magnetic-field
dependence of the Green's function were explicitly evaluated,
the Dyson equation,
\begin{equation}
G^{-1}=G_0^{-1}-\Sigma,
\end{equation}
would give
\begin{equation}
\frac{d G}{d \bm{B}}=-G\left(\frac{d G_0^{-1}}{d \bm{B}}-\frac{d\Sigma}{d\bm{B}}\right)G.
\label{eq:dG_dB}
\end{equation}
The magnetic-field dependence of the self-energy contains the
two-particle irreducible vertex through
\begin{equation}
\frac{d\Sigma}{d \bm{B}}=\frac{\delta\Sigma}{\delta G}\frac{d G}{d \bm{B}},
\qquad
\frac{\delta\Sigma}{\delta G}=\Gamma^{\rm irr}.
\label{eq:dSigma_dB}
\end{equation}
Thus, an explicit calculation of
$d G/d \bm{B}$ would in general require solving a
Bethe-Salpeter equation involving the two-particle irreducible
vertex $\Gamma^{\rm irr}$.

For the orbital magnetization, all contributions
associated with $d G/d \bm{B}$, including those
generated through
$\delta\Sigma/\delta G=\Gamma^{\rm irr}$, appear multiplied by
$\delta\Omega/\delta G$ in the total derivative of the
thermodynamic potential. They therefore vanish identically at
the stationary physical solution. Hence, no additional
two-particle response vertex has to be evaluated for the orbital
magnetization.

\section{\label{appendix:C}Conventional formalism of finite-temperature orbital magnetization}
In this section, we show the conventional formalism of finite-temperature orbital magnetization using thermal Green's function. The formalism can be expressed as the integral with respect to inverse temperature and chemical potential as explained below. First, we summarize the inverse temperature integral formalism derived in Ref.~\cite{Orbital_magnetization_2}, and then show the chemical potential integral formalism, whose computational cost is relatively lower than the former but still high.

Here, we show how to derive the inverse temperature integral formalism. The thermodynamic definition of finite-temperature orbital magnetization is given as
\begin{align}
    \bm{M}=-(\frac{\partial \Omega}{\partial \bm{B}})_{\mu,T,\bm{B}=\bm{0}},\label{eq:def_M}
\end{align}
where $\Omega$, $\bm{B}$, $\mu$ and $T$ are the grand thermodynamic potential, the magnetic field, the chemical potential and the temperature, respectively.
Recalling $K\equiv\Omega+ST$, where $\Omega$ and $S$ are the grand thermodynamic potential and the entropy of the system, we can transform Eq.~\eqref{eq:def_M} into the following
\begin{align}
    -(\frac{\partial K}{\partial \bm{B}})_{\mu,T}&=\bm{M}-T(\frac{\partial S}{\partial \bm{B}})_{\mu,T}\\
    &=\bm{M}-T(\frac{\partial \bm{M}}{\partial T})_{\mu,\bm{B}}\\
    &=\frac{\partial (\beta \bm{M})}{\partial \beta},
\end{align}
where $\beta\equiv\frac{1}{k_BT}$ is the inverse temperature of the system. In the second equality, Maxwell relation is used. 
This equation can be interpreted as the relation between the orbital magnetization at finite temperature, $\bm{M}$, and $\tilde{\bm{M}}\equiv-(\frac{\partial K}{\partial \bm{B}})_{\mu,T}$, where $\lim_{\beta\rightarrow\infty}\tilde{\bm{M}}$ corresponds to the orbital magnetization at zero temperature. Previous work \cite{Orbital_magnetization_2} has already derived the formulation of $\tilde{\bm{M}}$ as
\begin{widetext}
\begin{align}
    \tilde{M^a}=&(\frac{ie}{2\hbar})(\frac{1}{N\beta})\sum_{k,\omega_m}\epsilon_{abc}\Tr{[{H_0}-\mu\hat{1}+\frac{{\Sigma}}{2}]{G}(\frac{-\partial {G}^{-1}}{\partial k_b}){G}(\frac{-\partial {G}^{-1}}{\partial k_c}){G}}e^{i\omega_m 0^+}\nonumber\\
    &+(\frac{1}{2N\beta})\sum_{\bm{k},\omega_m}\Tr{[{H_0}+(i\omega_m-\mu)\hat{1}]{G}(\frac{\partial {\Sigma}^{(B)}}{\partial B_a})_{\bm{B}=0}{G}},
\end{align}
where $\hat{1}$, ${G}(\bm{k},i\omega_m)\equiv[(i\omega_m+\mu)\hat{1}-{H_0}(\bm{k})-{\Sigma}(\bm{k},i\omega_m)]^{-1}$, ${H_0}$, ${\Sigma}$ and $\omega_m$ are identity matrix, full Green's function, noninteracting part of Hamiltonian, the electron self-energy and the fermionic Matsubara frequency, respectively. Assuming the self-energy is local, we can simplify the above formula into the following
\begin{align}
    \tilde{M^a}=&(\frac{ie}{2\hbar})(\frac{1}{N\beta})\sum_{\bm{k},\omega_m}\epsilon_{abc}\Tr{[{H_0}-\mu\hat{1}+\frac{{\Sigma}}{2}]{G}\hat{v}^b_{\bm{k}}{G}\hat{v}^c_{\bm{k}}{G}}e^{i\omega_m 0^+}.\label{eq:M_tilde_Matsubara_sum}
\end{align}

In order to calculate the finite-temperature orbital magnetization, the integral of $\tilde{\bm{M}}$ with respect to $\beta$, 
\begin{align}
    \bm{M}(\beta)=\frac{1}{\beta}\int_0^\beta d\beta' \tilde{M}(\beta'),
\end{align}
is needed. However, the computational cost of naive implementation of the above formula is too high, because the temperature range for this integral is from $\infty$ to the system temperature.

Next, we derive another formulation of finite-temperature orbital magnetization using the integral with respect to the chemical potential, $\mu$, as

\begin{align}
    M^a&=\int_{-\infty}^\mu d\mu'\tilde{M'}^{a}(\mu')\label{eq:M_chem_int}\\
    \tilde{M'}^{a}(\mu)&\equiv\frac{e}{\hbar}\frac{i\epsilon_{abc}}{4N\beta}\sum_{\bm{k},\omega_m}\Tr{[{H_0}+(i\omega_m-\mu)\hat{1}][{G}\hat{v}_{\bm{k}}^b{G}\hat{v}_{\bm{k}}^c{G}]}e^{i\omega_m 0^+}.\label{eq:M_general}
\end{align}

The advantage of this formulation is that the integration range is restricted to the bandwidth, which reduces the computational costs compared with the inverse temperature integral formulation. However, its calculation cost is still high, because the self-energy at each $\mu$ should be calculated by DMFT loop. In this sense, it is more convenient to use Eq. \eqref{eq:orbmag_new}, which requires only a single DMFT loop for each temperature and chemical potential.

\subsection{Derivation of Eq.~\eqref{eq:M_general}}
We summarize the derivation of Eq.~\eqref{eq:M_general}. The derivation for Eq.~\eqref{eq:M_general} is similar to that for Eq.~\eqref{eq:M_tilde_Matsubara_sum} obtained by the previous work \cite{Orbital_magnetization_2}. Here is the derivation of $\tilde{\bm{M}'}$ from its thermodynamic definition 
\begin{align}
    \tilde{\bm{M}'}\equiv\frac{\partial \bm{M}}{\partial \mu},
\end{align}
which naturally leads Eq.~\ref{eq:M_chem_int}. Applying the Eq. \eqref{eq:def_M} into the above, we obtain the following expression
\begin{align}
    \tilde{\bm{M}'}&=-\frac{\partial^2 \Omega}{\partial \bm{B}\partial \mu}\\
    &=\frac{\partial n}{\partial \bm{B}}\label{eq:def_M_tilde},
\end{align}
where we use the relation $n=-\frac{\partial\Omega}{\partial\mu}$ in the second equality. At the Hamiltonian level, the magnetic field, $\bm{B}$, comes from the vector potential, $\bm{A}$. For the uniform magnetic field, we first assume the vector potential with long wavelength, $\bm{A}(\bm{r})=\bm{A_q}e^{i\bm{q\cdot r}}$ and take the limit of $\bm{q}\rightarrow 0$. By this procedure, we can rewrite Eq.~\eqref{eq:def_M_tilde} into $\tilde{\bm{M}^{'}}=\frac{i}{2}(\nabla_{\bm{q}}\times\frac{\partial n}{\partial \bm{A_q}})|_{\bm{q}\rightarrow 0}$. Compared with $\tilde{\bm{M}}\equiv-(\frac{\partial K}{\partial\bm{B}})_{\mu,T}=-\frac{i}{2}(\nabla_{\bm{q}}\times\frac{\partial K}{\partial \bm{A_q}})|_{\bm{q}\rightarrow 0}$, $\tilde{\bm{M}'}$ is given by replacing $-K$ with $n$. $K$ and $n$ can be calculated as
\begin{align}
    K&=\frac{1}{2N\beta}\sum_{\bm{k},\omega_m}\mathrm{Tr} \{[{H}^{(A)}_{0,\bm{k-q}/2,\bm{k+q}/2}+(i\omega_m-\mu)\hat{1}\delta_{\bm{q,0}}]\times{G}^{(A)}_{\bm{k-q}/2,\bm{k+q}/2}\}e^{i\omega_m 0^+},\\
    n&=\frac{1}{N\beta}\sum_{\bm{k},\omega_m}\Tr{{G}^{(A)}_{\bm{k-q}/2,\bm{k+q}/2}}e^{i\omega_m 0^+}.
\end{align}
Changing $-\frac{1}{2}[{H}^{(A)}_{0,\bm{k-q}/2,\bm{k+q}/2}+(i\omega_m-\mu)\hat{1}\delta_{\bm{q,0}}]$ with unity, the same procedure shown in the previous work leads the Eq.~\eqref{eq:M_general}.

\section{\label{appendix:D}Sparse sampling for transport calculation}
For transport calculation using thermal Green's function, Fourier transformation between imaginary time and Matsubara frequency is usually needed. However, such a Fourier transformation entails high computational cost at a very low temperature. This is because the interval of Matsubara frequency becomes smaller at lower temperature, which increases the number of Matsubara frequencies to be summed up in a certain energy scale. 

A recently developed compact representation of thermal Green's functions, namely the intermediate-representation (IR) basis, can reduce the computational cost of such a Fourier transformation.

In this paper, we use IR basis for efficient Fourier transformation of various correlation functions and Green's functions. The calculation steps for various correlation functions are as follows. First, we define thermal Green's function, $G(\bm{k},i\omega)$, or imaginary time derivative of thermal Green's function, $\frac{dG}{d\tau}(\bm{k},i\omega)\equiv \hat{\bm{1}}-i\omega G(\bm{k},i\omega)$, in Matsubara frequency domain, and evaluate $G_l$ and $(\frac{dG}{d\tau})_l$ with sparse sampling method. Then, we reproduce those functions in imaginary time domain using $G_l$, $(\frac{dG}{d\tau})_l$ and $U_l(\tau)$ without direct Fourier transformation. Using these functions in the imaginary time domain, in order to avoid the summation on Matsubara frequency in Eqs.~\eqref{eq:Phi_11} and \eqref{eq:Phi_12}, we first calculate the correlation functions in imaginary time domain as
\begin{align}
    \Phi_{11}^{\mu\nu}(\tau)&=-\frac{e^2}{V}\sum_{\bm{k}}\Tr[\hat{v}_{\bm{k}}^\mu G(\bm{k},-\tau)\hat{\Gamma}_{\bm{k}}^\nu G(\bm{k},\tau)],\\
    \Phi_{12}^{\mu\nu}(\tau)&=\frac{e}{2V}\sum_{\bm{k}}\mathrm{Tr}[\hat{v}_{\bm{k}}^\mu \frac{\partial G(\bm{k},\tau)}{\partial\tau}\hat{\Gamma}_{\bm{k}}^\nu G(\bm{k},-\tau)+\hat{v}_{\bm{k}}^\mu G(\bm{k},\tau)\hat{\Gamma}_{\bm{k}}^\nu \frac{\partial G(\bm{k},-\tau)}{\partial\tau}].
\end{align}
Then, we evaluate IR coefficients of correlation functions, $\Phi_{ij,l}$, by sparse sampling on imaginary time domain, and reproduce the correlation functions in Matsubara frequency domain by using $\Phi_{ij,l}$ and $\hat{U}(i\omega_m)$. Here, we note that the logistic kernel used for correlation functions is bosonic, which is different from that for fermionic Green's function.

\section{\label{appendix:E}Cancellation between $\mathscr{L}_{12}$ and $M_{\rm orb}$}
    \begin{figure}[H]
    \centering
    \includegraphics[width=0.9\textwidth]{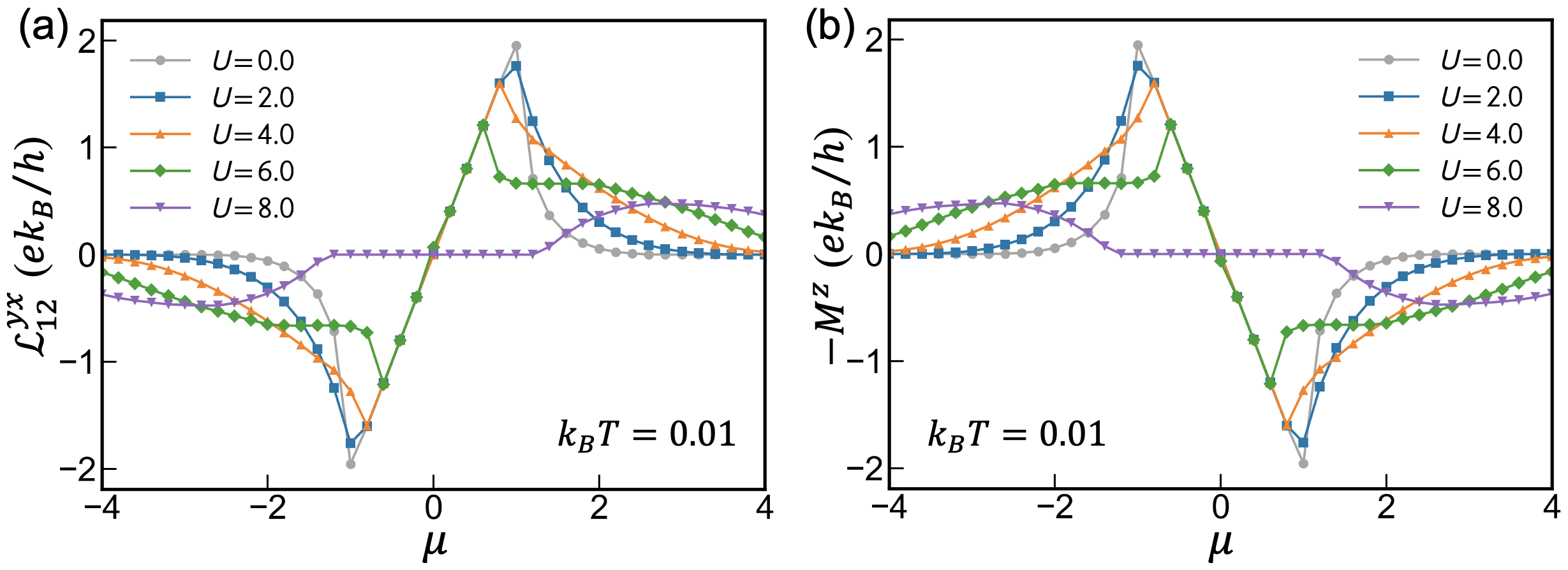}
    \caption{The chemical potential dependence of (a) $\mathscr{L}_{12}$ and (b) $M_{\rm orb}$ at $U=0,2,4,6,8$, respectively.}
    \label{fig:AppendixE}
\end{figure}
\end{widetext}
Figure~\ref{fig:AppendixE} shows the chemical potential dependence of $\mathscr{L}_{12}$ and $M_{\rm orb}$ in the Haldane-Hubbard model. All parameters used here are the same as those used in the main text. The sign of $\mathscr{L}_{12}$ is opposite to that of the orbital magnetization contribution, leading to a strong cancellation between the two terms. As a result of this cancellation, the resulting $\alpha$ is approximately four orders of magnitude smaller than the individual contributions (see Fig.~\ref{fig:Fig4}(b)).

Furthermore, the chemical-potential dependence of the orbital magnetization satisfies the Středa relation, which provides a thermodynamic relation between the orbital magnetization and the AHC in the gap~\cite{Orbmag_and_AHE}. For $U=0,2,4,$ and $6$, where the system has Chern number $C=2$, the chemical potential derivative of the orbital magnetization in the gap takes the same quantized value. In contrast, for $U=8$, where the Chern number becomes zero, the chemical potential derivative of the orbital magnetization also vanishes in the gap. These results confirm that the formula for the orbital magnetization including electron-correlation effects used in this study is consistent with our calculation of the AHC.

\bibliography{main}
\end{document}